%% file: main.tex
\pdfoutput=1
\newcommand{\PaperTitle}{Measuring the Communication Demands of Mixture-of-Experts Inference}

\documentclass[10pt,sigconf,letterpaper,nonacm]{acmart}

\usepackage{graphicx}
\usepackage{xspace}
\usepackage{multirow}
\usepackage{booktabs}
\usepackage{tabularx}
\usepackage{tikz}
\usepackage{xcolor}
\usepackage{iftex}
\usepackage{threeparttable}
\usepackage{flushend}

\begin{document}

\title{\PaperTitle}

\author{Jason Miller}
\affiliation{%
  \institution{University of Oxford}
  \city{Oxford}
  \country{United Kingdom}
}
\email{jason.miller@eng.ox.ac.uk}

\author{Alex Lozano}
\affiliation{%
  \institution{University of Oxford}
  \city{Oxford}
  \country{United Kingdom}
}
\email{alex.lozano@eng.ox.ac.uk}

\author{Haoxiang Huang}
\affiliation{%
  \institution{University of Oxford}
  \city{Oxford}
  \country{United Kingdom}
}
\email{haoxiang.huang@eng.ox.ac.uk}

\author{Amro Awad}
\affiliation{%
  \institution{University of Oxford}
  \city{Oxford}
  \country{United Kingdom}
}
\email{amro.awad@eng.ox.ac.uk}

\author{Noa Zilberman}
\affiliation{%
  \institution{University of Oxford}
  \city{Oxford}
  \country{United Kingdom}
}
\email{noa.zilberman@eng.ox.ac.uk}

\begin{abstract}
As the balance of artificial intelligence workloads shifts from training toward inference, understanding the communication demands of distributed model serving has become crucial. Large language models (LLMs) are commonly deployed across multi-GPU serving systems, where the model architecture and parallelization strategy determine the communication demand. However, distributed inference deployments are relatively recent and often proprietary, limiting access to communication traces and leaving their networking characteristics less understood. This paper characterizes the communication footprint of aggregated and disaggregated LLM inference across large models on NVIDIA A100 and B200 GPUs. We provide three key analyses: (i) how prefill dominates collective communication volume while decode generates most collective calls in disaggregated serving; (ii) how parallelization changes collective algorithm selection and can generate $2.28\times$ as many calls with only 10.1\% more bytes; and (iii) how KV-cache transfers exhibit a disproportionate number of copy operations relative to data volume, with Qwen3-235B transferring 33\% fewer bytes than DeepSeek-V3 but issuing approximately $22\times$ more copy operations. Our findings highlight the heterogeneous communication requirements of distributed serving and motivate phase- and parallelism-aware communication algorithms in future inference systems.
\end{abstract}

\maketitle

\section{Introduction}
\label{sec:introduction}

The rapid growth of large language model (LLM) sizes has driven artificial intelligence (AI) workloads toward progressively larger multi-accelerator deployments~\cite{10.1145/3789240.3829152, 10.1145/3458817.3476209, araujo2026resilientaisupercomputernetworking}. As LLM performance generally improves with scale~\cite{kaplan2020scalinglawsneurallanguage}, \textit{Mixture-of-Experts} (MoE)~\cite{shazeer2017outrageously} models have emerged as a scaling option to increase model capacity without proportionally increasing computation per token~\cite{10.1145/3718958.3750506}. MoE models use a gating function to dynamically route each token to a subset of experts. When experts are distributed across accelerators, token dispatch and aggregation introduce additional communication overhead that can limit serving scalability~\cite{316662, 288705}.

Although distributed training communication has been extensively characterized~\cite{10.1145/3712285.3759838, 285119, 10664412, 10.1145/3730567.3764494, 10.1145/3419394.3423637}, publicly available inference communication traces are currently scarce, leaving inference networking less understood. Recent studies have examined inference communication patterns under different model parallel configurations~\cite{10.1145/3786335.3813165, 11244786}. However, it remains unclear how collective communication and its  algorithm selection vary across inference phases and serving configurations. Key-value (KV) cache transfer patterns in disaggregated serving are likewise insufficiently characterized.

To address this gap, we present an empirical measurement and characterization of communication in distributed inference serving. We compare aggregated and prefill-decode disaggregated execution across several large MoE models. Our analysis examines how communication volume arises from the transfer size and frequency of collective operations and memory copies, including KV-cache movement. We further examine how these differences are reflected in NVIDIA Collective Communications Library (NCCL) algorithm selection. Lastly, we demonstrate how expert demand varies across inference phases.

In summary, we make the following three contributions:
\begin{itemize}
    \item We analyze five frontier MoE models using up to eight interconnected NVIDIA A100 or B200 GPUs and show that prefill dominates collective communication input bytes, whereas decode accounts for more collective calls, placing different demands on the network.
    \item We show that parallelization strategy alters collective communication behavior, with some configurations generating $2.28\times$ as many collective calls despite increasing collective bytes by only 10.1\%.
    \item Our KV-cache analysis reveals a transfer volume and copy granularity mismatch, as Qwen3-235B transfers 33\% fewer bytes than DeepSeek-V3 but issues approximately 22$\times$ as many GPU copy operations. We quantify CUDA submission overhead and show how consumer-initiated KV transfers affect producer-side KV memory retention.
\end{itemize}

\section{Background}
\label{sec:background}

\subsection{LLM Inference Traits and Behaviors}
\label{sec:inference_architecture}
LLM inference systems process input prompts and generate output sequences, with token lengths varying across requests. Transformer-based LLMs~\cite{3295222.3295349} process tokens through layers containing attention and feed-forward network components. LLMs generate tokens autoregressively, caching previously computed key-value (KV) token representations in a \textit{KV-cache}. The KV-cache is populated during prompt processing, then accessed and appended to during token generation, with its size depending on model and attention architecture. Differences in token processing and KV-cache access distinguish the two phases of LLM inference known as \textit{prefill} and \textit{decode}. Prefill processes prompt tokens in parallel, while decode generates tokens sequentially; each imposes differing communication demands.

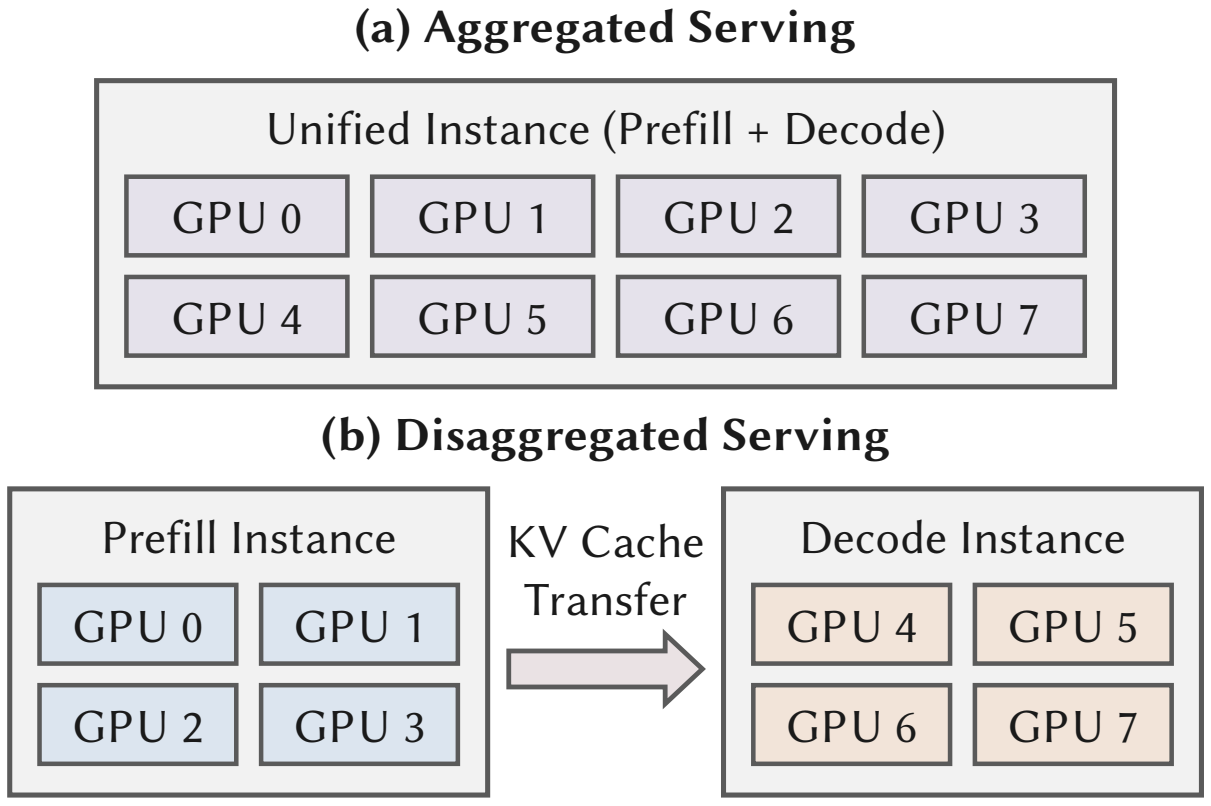
\begin{figure}[H]
    \centering
    \input{serving_diagram}
    \caption{Aggregated vs.\ disaggregated LLM serving.}
    \Description{Diagram comparing aggregated and disaggregated LLM serving.}
    \label{fig:disaggregated_serving}
\end{figure}

\subsection{Prefill-Decode Disaggregation}
Serving systems commonly use two forms of distributed inference execution known as \textit{aggregated} and \textit{disaggregated} serving. In conventional aggregated serving (Fig.~\ref{fig:disaggregated_serving}a), both the prefill and decode phases execute over the same pool of accelerators. Disaggregated serving (Fig.~\ref{fig:disaggregated_serving}b) instead exploits the different computation and memory requirements of prefill and decode by assigning each phase to separate accelerator groups, potentially using different hardware optimized for their respective communication and memory demands~\cite{3691938.3691949, 10609649, 3691938.3691945}. However, this separation requires transferring the KV-cache generated during prefill to the decode group of accelerators before token generation can continue. This introduces additional data movement while changing the underlying communication patterns used by the system.

\textbf{KV-Cache Transfer Mechanisms.} Modern serving systems commonly manage the KV-cache using fixed block sizes to accommodate varying request lengths~\cite{10.1145/3600006.3613165}. KV-cache size is dependent on model attention architecture. Approaches such as Multi-head Latent Attention (MLA)~\cite{10.1145/3695053.3731412} and Grouped-Query Attention (GQA)~\cite{ainslie-etal-2023-gqa} both produce different representations and memory requirements. For example, MLA retains compressed latent representations and GQA shares key-value heads across query heads. The serving system organizes these representations into memory regions that a transfer backend commonly maps onto GPU copy operations. Consequently, the data volume and number of copies depend on the model and transfer implementation~\cite{3724648.3724658, 10.1145/3789240.3829139}.

\subsection{Parallelization Strategies}
Large LLMs can exceed the memory capacity of a single accelerator, requiring serving systems to distribute model execution across multiple GPUs~\cite{10.1145/3718958.3750506}. Tensor parallelism (TP)~\cite{10.1145/3458817.3476209} partitions tensor computations across accelerators, requiring collective operations to exchange and aggregate intermediate results. Sequence parallelism (SP)~\cite{MLSYS2023_80083951, 11617445} distributes token representations across accelerators, inducing inter-accelerator communication to exchange intermediate activations. Expert parallelism (EP)~\cite{lepikhin2021iclr-gshard} distributes experts across accelerators, requiring communication to dispatch tokens to selected experts and aggregate their outputs.

\section{Measurement Methodology}
\label{sec:dataset}

\begin{figure}[t]
    \centering
    \includegraphics[width=\columnwidth]{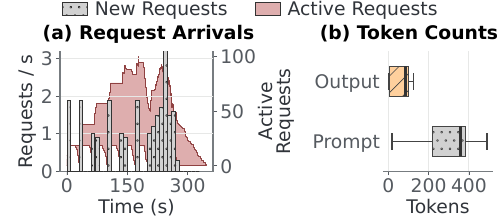}

    \caption{Request arrival times and number of active requests with corresponding token distribution. Requests in progress vary across configurations.}
    \Description{Figure showing request arrival times and input/output lengths for the BurstGPT-derived requests.}
    \label{fig:workload}
\end{figure}

To better understand the communication characteristics of distributed LLM inference, we analyze intra-node inference captures on two-, four-, and eight-GPU groups containing NVIDIA A100 and B200 accelerators. For inference purposes, eight B200 GPUs are enough to run current large open-source MoE models under aggregated configurations. Our primary analysis focuses on the $5$ large MoE models running on the B200 GPUs. Evaluation on A100 is limited to smaller models that fit their memory size (see Appendix~\ref{sec:app_workloads}). Each workload run executes the same $236$-request workload that matches ShareGPT~\cite{sharegpt_vicuna_unfiltered} prompts to request arrival times and matching lengths from BurstGPT~\cite{10.1145/3711896.3737413}. The selected workload allows us to examine how communication changes as the system handles a mixture of concurrent work under a bounded context. Figure~\ref{fig:workload} shows the request arrival times and concurrency and the distribution of token lengths.

We examine tensor, sequence, and expert parallelism within these configurations since large models consume substantial accelerator memory and therefore may require distributed execution. Model architectures constrain the available partitioning strategies, while the GPU group sizes and parallelization degree are selected for each experiment. Other strategies such as data parallelism~\cite{DBLP:journals/pvldb/LiZVSNLPSVDC20} alone require model replication which is constrained by memory capacity, and pipeline parallelism~\cite{3454287.3454297} introduces inter-stage traffic beyond the scope of our intra-layer communication analysis. GPU execution traces are collected using NVIDIA Nsight Systems with inserted NVTX markers and a modified vLLM runtime~\cite{vllm}. Collective communication uses NCCL, with vLLM's custom AllReduce disabled for standard communication operations~\cite{11244786}. The traces capture collective operation calls and their input bytes alongside GPU copy operations. Detailed hardware and runtime configurations with our fully evaluated workloads are provided in Appendix~\ref{sec:setup}.

\begin{table}[t]
\centering
\caption{Configurations evaluated in this work. Full list can be seen in Appendix~\ref{sec:app_workloads}.}
\label{tab:main_configs}
\small
\setlength{\tabcolsep}{3pt}
\begin{tabularx}{\columnwidth}{@{}l>{\raggedright\arraybackslash}X l l@{}}
\toprule
\textbf{Mode} & \textbf{Models} & \textbf{GPUs} & \textbf{Parallelism} \\
\midrule
Agg. & DeepSeek-V3, Maverick, Qwen3-235B & 8 B200   & TP8/EP8/SP8      \\
P/D  & DeepSeek-V3, Maverick, Qwen3-235B & $2\times4$ B200 & TP4/EP4/SP4 each \\
Agg. & Qwen3-235B                        & 8 B200   & TP8              \\
P/D  & Qwen3-30B                         & $2\times1$ A100 & TP1 each         \\
\bottomrule
\end{tabularx}

\smallskip
\begin{minipage}{\columnwidth}\small
Weights: DeepSeek-V3 FP8; Qwen BF16; Maverick BF16 (Agg.) and FP8 (P/D).
\end{minipage}
\end{table}

\textbf{Limitations.} Tracing collective operations and expert routing introduces measurement overhead that may impact GPU execution and communication timings~\cite{nvidia_nsys_overhead, nvidia_cupti_overhead}. Consequently, measured request latencies and communication durations are unfaithful to execution without tracing. We therefore focus on the communication characteristics that remain unimpaired by observer overhead. Furthermore, our traces capture NCCL-level collective operations but do not expose lower-level NVLink communication.

\begin{figure}[t]
    \centering
    \includegraphics[width=\columnwidth]{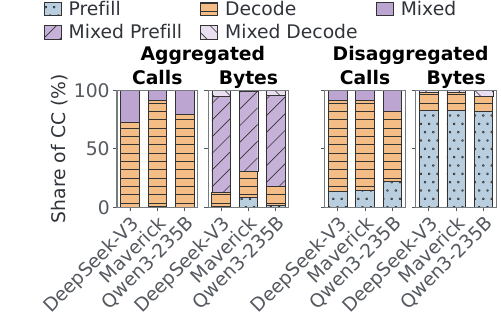}
    \caption{Distribution of collective calls and input bytes across aggregated and disaggregated serving.}
    \Description{Figure showing the percentage of calls and collective bytes across disaggregated serving for the DeepSeek-V3, Maverick, and Qwen3-235B models.}
    \label{fig:calls_vs_bytes}
\end{figure}

\section{Inference Communication}
\label{sec:llm_communication}

This section compares collective communication across Llama-4 Maverick~\cite{Meta2025Llama4}, DeepSeek-V3~\cite{10.1145/3695053.3731412}, and Qwen3-235B~\cite{yang2025qwen3technicalreport}. Aggregated serving uses a single eight-GPU group with TP8/EP8/SP8, whereas disaggregated uses separate four-GPU prefill and decode groups, each configured as TP4/EP4/SP4. Maverick uses BF16 weights for aggregated serving and disaggregated serving needs FP8 to meet memory constraints.

\textbf{Collective Communication Frequency and Volume.} We define collective input volume as the sum of input tensor bytes supplied to NCCL by participating GPU ranks. AllGather counts each rank's input and ReduceScatter counts its full reduction. Our measurements show a substantial difference between the number of collective operations and their input data volumes. This distinction also appears across hardware generations: B200 generates 42.1\% more collective participant calls than A100, despite only a 0.46\% increase in collective input bytes (Appendix~\ref{sec:a100_b200}). Figure~\ref{fig:calls_vs_bytes} shows that decode accounts for 59.6--77.5\% of collective calls for the three disaggregated workloads. In contrast, prefill accounts for 82.3--83.0\% of the collective input bytes. Prefill processes multiple prompt tokens concurrently, generating larger collective transfer sizes. Conversely, decode processes smaller token batches, resulting in frequent smaller collective operations.

In aggregated serving, vLLM's continuous batching can combine both prefill and decode requests in one execution step. We label these steps as \textit{mixed}, since the collective operation may exchange intermediate representations of both phases. In disaggregated serving, these mixed steps occur within the decode accelerator group when vLLM recomputes the final prompt token to obtain the next token's logits. To estimate phase contribution, we allocate bytes to their corresponding scheduled token counts. This estimate suggests that prefill contributes a majority of the collective bytes.

\begin{figure}[t]
    \centering
    \includegraphics[width=\columnwidth]{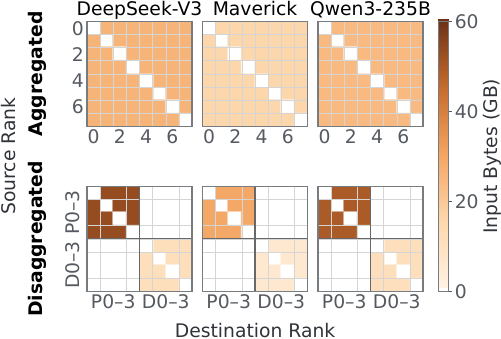}
    \caption{Collective input bytes (GB) across GPU ranks in aggregated (top) and disaggregated (bottom) serving. P indicates a prefill GPU and D indicates a decode GPU.}
    \Description{Collective input bytes (GB) across GPU ranks in aggregated (top) and disaggregated (bottom) serving.}
    \label{fig:collective_matrix}
\end{figure}

Figure~\ref{fig:collective_matrix} shows how collective input volume also differs across configurations. While combining the traffic of both four-GPU groups, disaggregated serving corresponds to 46.2--50.4\% fewer collective input bytes than the eight-GPU aggregated configurations. DeepSeek-V3 decreases from 1,417.9 GB to 763.4 GB, Maverick from 841.1 GB to 417.6 GB, and Qwen3-235B from 1,337.7 GB to 714.7 GB. These configurations also differ in parallelization. For example, Qwen3-235B executes a similar number of AllReduce operations in both configurations (37,430 versus 37,620). However, since the number of GPUs within a TP group is halved, its accounted AllReduce volume decreases from 594.9 GB to 285.4 GB. These observations reveal differing communication requirements across inference phases. Prefill accounts for most traffic volume in both aggregated and disaggregated serving, showing the importance of efficiently handling larger transfers. In contrast, decode accounts for most collective calls, suggesting it may be sensitive to the efficiency of frequently submitted collective and per-operation coordination.

\begin{figure}[htbp!]
    \centering
    \includegraphics[width=\columnwidth]{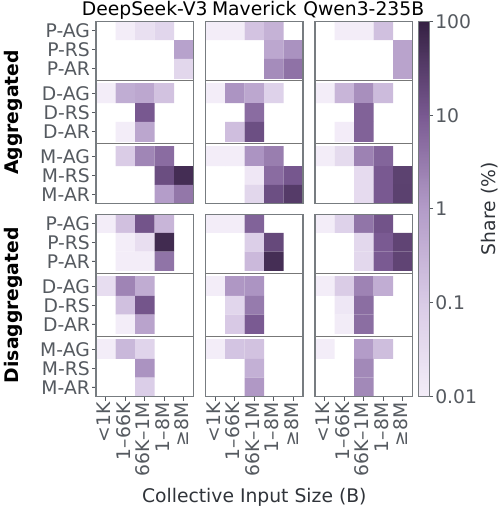}
    \caption{Collective communication size distribution across aggregated and disaggregated workloads. P denotes prefill; D denotes decode; M denotes mixed.}
    \Description{Collective communication operation size distribution across aggregated and disaggregated workloads.}
    \label{fig:collective_bytes}
\end{figure}

\textbf{Collective Primitive and Input Sizes.} Figure~\ref{fig:collective_bytes} further distinguishes the communication workload by collective primitive and input size. The workloads demonstrate different combinations of AllGather (AG), ReduceScatter (RS), and AllReduce (AR) operations across the execution phases. In aggregated serving, mixed RS and AR operations contribute to larger collective inputs which commonly exceed 1.05 MB. Decode RS and AR operations concentrate their input size in the 65.54 KB--1.05 MB range. However, disaggregated serving exhibits a different distribution. Larger RS and AR sizes are primarily associated with prefill. These concentrations also vary across models. In disaggregated serving, the maximum prefill RS and AR input sizes are 3.67 MB for DeepSeek-V3, 2.62 MB for Maverick, and 16.78 MB for Qwen3-235B. Collective sizes depend on token counts and activation partitioning across accelerators. This variation suggests that collective algorithms optimized for large prefill inputs may not be suitable for the smaller operations frequently used during decode.

\begin{figure}[t]
    \centering
    \includegraphics[width=\columnwidth]{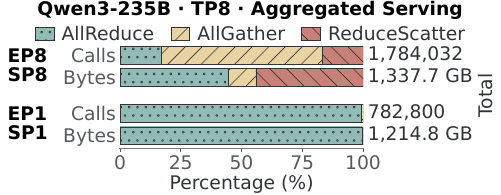}
    \caption{Distribution of collective primitives used for Qwen3-235B under different EP and SP with fixed TP.}
    \Description{Figure showing the distribution of collective primitives used for Qwen3-235B under different EP and SP with fixed TP.}
    \label{fig:qwen_parallelization}
\end{figure}

\textbf{Impact of Parallelization Strategies.} Beyond model architecture, the parallelization strategy used also influences collective communication. To isolate this behavior, we examine Qwen3-235B under different EP and SP configurations while holding TP constant. As a result of the selected backend, EP uses AllGather and ReduceScatter instead of AllToAll or peer-to-peer transfers. Figure~\ref{fig:qwen_parallelization} shows the resulting collective primitive split. We observed that the EP1/SP1 configuration concentrates 99.6\% of collective input bytes as AR operations. On the other hand, EP8/SP8 shows a more balanced distribution across 44.5\% AR, 44.1\% RS, and 11.4\% AG. This shift shows that parallelization not only influences communication size, but also which communication primitives are dominantly used during execution. This parallelization shift results in a $2.28\times$ increase in collective operations but only 10.1\% more input bytes.

\begin{figure}[t]
    \centering
    \includegraphics[width=0.95\columnwidth]{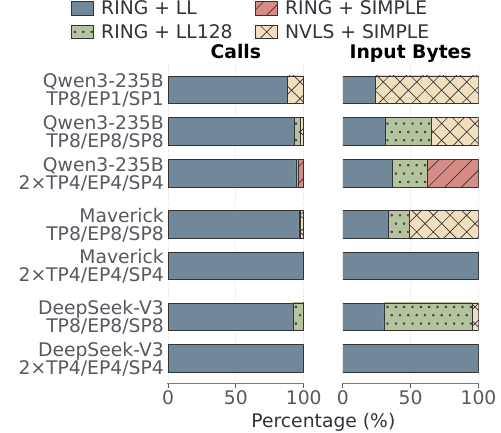}
    \caption{NCCL algorithm and protocol use by collective calls and collective input bytes.}
    \Description{Figure showing the NCCL algorithm and protocol use by collective calls and collective input bytes.}
    \label{fig:nccl_protocol}

\end{figure}

\textbf{Collective Algorithms and Protocols.} Beyond collective primitives, serving configurations also differ across the selected algorithms and protocols used, as shown in Figure~\ref{fig:nccl_protocol}. NCCL selects collective algorithms such as RING and NVLink SHARP (NVLS) together with protocols like LL, LL128, and SIMPLE. RING organizes communication in a ring across GPUs and NVLS offloads reductions to NVLink switches. LL prioritizes latency and LL128 balances latency with bandwidth. SIMPLE favors bandwidth overall. These choices affect how GPUs exchange data and coordinate their communication. For example, small collectives may have a large overhead of starting and coordinating each operation relative to its data transfer size. Larger collectives may place greater importance on using the available bandwidth efficiently. NCCL therefore selects different implementations depending on the collective and transfer size.

In our captures, RING with LL dominates collective calls since numerous small collective inputs use this combination (below 1.05 MB), whereas fewer large collective inputs account for substantial input volume and therefore use different implementations. Parallelization further changes the implementation mix by changing which collective primitives carry the larger traffic. For example, Qwen3-235B using TP8/EP1/SP1 mainly uses AR, where its inputs above 8.39 MB use NVLS with SIMPLE. Under TP8/EP8/SP8, however, large AR operations utilize NVLS, but large input volume transitions to RS, whose inputs predominantly use RING with LL128. In contrast, disaggregated serving shows Qwen's four-GPU groups use RING with LL128 even for AllReduce inputs of at least 8.39 MB. The observed implementation mix therefore depends on both the workload and its parallelization strategies. We observe that NVLS in-switch reduction is no longer selected in our disaggregated configurations, showing that fewer-hop rings are preferred for the four-GPU groups.

\section{KV-Cache Traffic}
\label{sec:kv_traffic}

Disaggregated inference introduces communication beyond parallelization-dependent and collective communication traffic. Once prefill produces the KV-cache, its state must be transferred to the accelerators responsible for decode. In our single node domain, this happens using GPU peer-to-peer copies between the two serving groups. We first characterize these transfers before analyzing how the serving runtime submits communication and observes its completion.

\begin{figure}[t]
    \centering
    \includegraphics[width=\columnwidth]{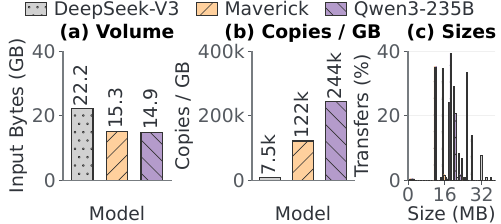}
    \caption{KV-cache transfer volume and copy counts.}
    \Description{Figure showing KV-cache transfer volume and copy operations in disaggregated serving.}
    \label{fig:kv_cache}
\end{figure}

\textbf{KV-Cache Transfer Volume and Granularity.} A transfer comprises the KV-cache associated with one request and decode worker. Moving the KV-cache may require multiple GPU copy operations, each covering individual memory regions. Figure~\ref{fig:kv_cache} shows the recorded KV-cache transfer volumes and copy operations across the evaluated models. Figure~\ref{fig:kv_cache}(b) shows individual GPU peer-copy operations normalized by GB transferred, whereas Figure~\ref{fig:kv_cache}(c) shows the transfer sizes that vary per request and decode workers. Across the four decode GPUs, DeepSeek-V3 transfers 22.22 GB of KV data, compared with 15.26 GB for Maverick and 14.94 GB for Qwen3-235B. Although Maverick and Qwen transfer less data in comparison to DeepSeek, they incur substantially more copy operations. Maverick and Qwen use individual copy sizes of 8.192 KB and 4.096 KB. DeepSeek uses variable copy sizes averaging 133.9 KB.

To characterize this copy granularity independently of total transfer volume, we normalize the number of copy operations by the amount of data transferred. A higher number of copies per GB demonstrates smaller average transfer sizes. DeepSeek-V3 requires approximately 7,468 copies per GB, compared with 122,070 for Maverick and 244,141 for Qwen. As a result, Qwen transfers approximately 33\% fewer bytes than DeepSeek-V3 while issuing around 22 times as many copy operations. These observations demonstrate that KV-cache traffic should not be characterized by transfer volume alone. Although the three models move large amounts of data, their copy granularities differ substantially.

These differences suggest that KV-cache communication costs depend on both transferred bytes and copy granularity. Smaller copies may introduce submission and scheduling overhead, potentially limiting transfer efficiency even when data volume is lower. To examine this further, we look at the host-side submission of these GPU copies using captures with the communication profiler disabled. Although the median CUDA submission times are similar across models (2.15--2.24~\(\mu\)s), their accumulated CUDA API times differ substantially. Qwen3-235B has 29.30~s of summed submission time across four workers, including 15.48~s of command-buffer waits. Maverick records 9.07~s and 3.21~s, respectively.

\textbf{KV-Cache Memory Retention.} We look at how the serving runtime initiates KV-cache movement and manages its associated memory. In our captured workloads, KV-cache transfers are consumer-initiated. The decode workers issue asynchronous reads after receiving the necessary request metadata and completing the necessary handshake. Prefill workers retain these KV-cache blocks until the decode workers notify for their release. This includes when requests are idle in the decode scheduler. Consequently, the lifetime of producer-side KV-cache allocations depends on the consumer's scheduling and notification behavior.

We further examine producer-side retention using collected Qwen3-30B captures that include memory tracing enabled. In two baseline runs, median retention from completed-prefill handoff to release of the final KV block was 2.27--2.77~s, with 95th-percentile values of 35.83--36.92~s. Peak retained memory reached 10.05~GB, representing 61.9\% of the existing KV-cache pool. For the requests with the longest retention, over 97\% of that time passed before decode issued its KV read. Long retention may therefore be driven by waiting for decode rather than by the KV transfer itself. This mechanism motivates investigating whether earlier handoff or improved coordination with data transfers may benefit KV-cache memory management.

\begin{figure}[t]
    \centering
    \includegraphics[width=\columnwidth]{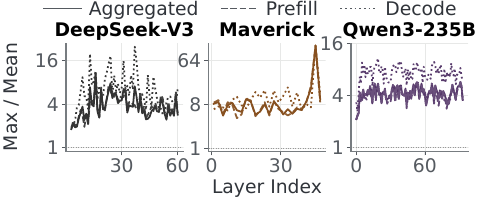}
    \caption{Expert routing imbalance across layers. A ratio of 1 indicates uniform routing; 2 indicates twice the average token count.}
    \Description{Expert routing imbalance across layers, measured as a ratio of the busiest expert's token count to the layer-wide mean. A ratio of 1 indicates uniform routing; 2 indicates twice the average token count.}
    \label{fig:expert_hotness}
\end{figure}

\section{Expert Routing and Hotness}
\label{sec:expert_hotness}

\textbf{Expert Routing Imbalance and Routing Demand.} Uneven token distribution in EP can form \textit{hot} experts, causing nonuniform expert demand and communication imbalances~\cite{10.1145/3718958.3750465}. Figure~\ref{fig:expert_hotness} reports the ratio of the busiest expert's accumulated token assignments to the mean across all experts in each layer. Assignments are aggregated across batches and workers within each group; one indicates uniform demand. DeepSeek-V3 and Qwen3-235B exhibit higher routing imbalance in some decode layers than in prefill. Maverick's cumulative imbalance peaks at layer \(45\), where the GPU holding the hottest expert records the longest expert computation in 96.18\% of execution steps. To examine how expert selection affects token dispatch, we map selected experts to GPU owners separate from the model's gating function. Across the eight-GPU aggregated captures, Maverick selects one owner per token-layer, while DeepSeek-V3 and Qwen3-235B select an average of 3.97 and 5.36 owners, respectively.

\section{Implications on Network Design}
\label{sec:network_design}

\textbf{Communication Across Inference Phases.} Prefill and decode exhibit different communication characteristics. Frequent small collectives introduce coordination costs and may stall GPUs as they wait for slower participants, even when the transferred data volume is small. In contrast, larger prefill collectives emphasize bandwidth efficiency. Communication systems must support both low per-operation latency and high data throughput. This motivates work on network designs that optimize toward simultaneously meeting both requirements, or on two separate systems that optimize for each phase.

\textbf{KV-Cache Transfer Granularity and Coordination.} Prefill-decode disaggregation introduces peer-to-peer copies whose granularity varies across model architectures. Qwen3-235B exhibits 15.48~s of accumulated command-buffer waiting during instrumented CUDA submissions. This motivates investigating mechanisms for efficient handling of fine-grained transfers, potentially involving copy batching and coalescing. The evaluated serving implementation used consumer-initiated asynchronous KV transfers that retained producer-side KV blocks until release notification from decode workers. Coordinating transfer scheduling with decode admission and memory release may therefore improve memory availability.

\textbf{Expert Routing and Communication Demand.} Our expert routing traces show that AllGather sends activations to GPUs without selected experts, accounting for 22\% of remote transfers in DeepSeek-V3 and 9\% in Qwen3-235B (Appendix~\ref{sec:activation_comm}). This suggests that selective unicast could avoid these unnecessary transfers. Our results suggest that MoE communication should account for expert placement and routing algorithms to reduce unnecessary data movement.

\section{Related Work}
\label{sec:related_work}
Prior studies characterize communication latency in distributed sparse learning~\cite{10.1145/3419394.3423637} and congestion in RDMA training datacenters~\cite{10.1145/3730567.3764494}. For LLM inference, Xu et al.~\cite{11244786} examined single-request inference for dense Llama models under 13 billion parameters. Their study primarily focuses on reporting tensor operation counts and sizes and did not consider MoE models or disaggregated serving.

Other recent work measures multi-node inference scaling and communication overhead~\cite{10.1145/3786335.3813165}, focusing on AllReduce performance under aggregated serving, primarily on dense Llama models with up to 405 billion parameters. This work goes significantly beyond, covering AllReduce, ReduceScatter, and AllGather communication and further exploring disaggregated MoE serving, NCCL algorithm selection and KV-cache transfer between disaggregated GPU groups.

\section{Conclusion}
\label{sec:conclusion}

This work presented an empirical characterization of distributed LLM inference serving configurations. Across both aggregated and disaggregated serving workloads, our measurements show that inference traffic cannot be characterized by model architecture alone. In practice, it is a complex function of model architecture and distribution, parallelization strategy, and KV-cache movement. Overall, our findings motivate phase-, parallelization-, and granularity-aware communication stacks and lay the groundwork for future inference characterization and distributed inference networks.

\section{Acknowledgments}
\label{sec:acknowledgments}

This work was funded by the Advanced Research + Invention Agency (ARIA) through project code NACB-PR01-P04.

\bibliographystyle{ACM-Reference-Format}
\bibliography{refs}

\newpage
\clearpage

\appendix

\section{Ethics}
This work does not raise any ethical issues, and complies with all applicable ethical standards of the authors’ home institution.

Our study uses publicly available ShareGPT~\cite{sharegpt_vicuna_unfiltered} prompts and BurstGPT~\cite{10.1145/3711896.3737413} derived workload traces. We replay these workloads on our A100 and B200 GPUs and do not monitor or record live user traffic.

\section{Generative AI}
As part of this research, Codex-GPT-6 Astra was used to help identify the code locations for inserting NVTX markers and assisting with writing Python scripts to parse experiment log files (e.g., NCCL). It was also used to assist in the development of trace collection and analysis code (Codex-GPT-6 Astra). All generated code was reviewed by the lead author before use.
We used generative AI tools (ChatGPT-6) to assist in improving the readability of this paper, and assist with plotting scripts used to format figures.

\section{Parallelization Strategy to Collective Operations}
Table~\ref{tab:parallel_comm} maps each parallelization strategy to the collective operations it commonly uses. Tensor parallelism combines partial results with AllReduce, while sequence parallelism splits this into a ReduceScatter and an AllGather. Expert parallelism often uses AllToAll to send tokens to their selected experts, but our vLLM captures use AllGather and ReduceScatter instead.

\section{Detailed Evaluation Set-Up}
\label{sec:setup}

\subsection{Cluster Configurations}
\begin{table}[H]
\centering
\caption{Hardware used for trace collection. Each capture ran on one node.}
\label{tab:trace_hardware}
\setlength{\tabcolsep}{3pt}
\small
\begin{tabularx}{\columnwidth}{@{}l*{2}{>{\raggedright\arraybackslash}X}@{}}
\toprule
\textbf{Property} & \textbf{A100 node} & \textbf{B200 node} \\
\midrule
GPU               & NVIDIA A100 SXM4 & NVIDIA B200 \\
GPUs per node     & 8                & 8 \\
GPUs per capture  & 2                & 2, 4, or 8 \\
Memory per GPU    & 80\,GB HBM2e     & 180\,GB HBM3e \\
NVLink enabled    & Yes              & Yes \\
NVLink generation & 3rd              & 5th \\
GPU-pair topology & \texttt{NV12}    & \texttt{NV18} \\
CPU model         & AMD EPYC 7742    & AMD EPYC 9575F \\
vCPUs             & 96               & 220 \\
Node RAM          & 844\,GiB         & 2.46\,TiB \\
NCCL              & 2.28.9           & 2.28.9 \\
NVIDIA driver     & 595.71.05        & 595.71.05 \\
\bottomrule
\end{tabularx}
\end{table}
\suppressfloats[t]
\begin{table}[t]
\centering
\begin{threeparttable}
\caption{Parallelization to collective operations.}
\label{tab:parallel_comm}
\renewcommand{\arraystretch}{1.2}
\setlength{\tabcolsep}{5pt}
\begin{tabularx}{\columnwidth}{@{}l>{\raggedright\arraybackslash}X@{}}
\toprule
\textbf{Parallelization Strategy} & \textbf{Collective Operation} \\
\midrule
Tensor Parallelism & AllReduce, AllGather, ReduceScatter \\
Sequence Parallelism & AllGather, ReduceScatter \\
Expert Parallelism & AllToAll, AllGather, ReduceScatter \\
\bottomrule
\end{tabularx}
\end{threeparttable}
\end{table}

\begin{table}[tbp]
\centering
\caption{Full workloads traced. P/D denotes prefill/decode
disaggregation; other runs use aggregated serving.}
\label{tab:full_traces}
\small
\setlength{\tabcolsep}{3pt}
\renewcommand{\arraystretch}{1.05}
\begin{tabularx}{\columnwidth}{@{}
  >{\raggedright\arraybackslash}X
  ll@{}}
\toprule
\textbf{Configuration} & \textbf{Weights} & \textbf{Mode} \\
\midrule

\multicolumn{3}{@{}l}{\textbf{DeepSeek-V3}} \\
4 B200, TP4/EP4/SP4              & FP8  & E \\
8 B200, TP8/EP8/SP8              & FP8  & G \\
8 B200, $2{\times}$(TP4/EP4/SP4) & FP8  & G (P/D) \\
\addlinespace[3pt]

\multicolumn{3}{@{}l}{\textbf{Kimi-K2-Instruct}} \\
8 B200, TP8/EP8/SP8              & FP8  & G \\
\addlinespace[3pt]

\multicolumn{3}{@{}l}{\textbf{Kimi-K2-Thinking}} \\
4 B200, TP4/EP4/SP4              & INT4 & E \\
\addlinespace[3pt]

\multicolumn{3}{@{}l}{\textbf{Llama 4 Maverick}} \\
8 B200, TP8/EP8/SP8              & BF16 & G \\
4 B200, TP4/EP4/SP4              & FP8  & E \\
8 B200, $2{\times}$(TP4/EP4/SP4) & FP8  & G (P/D) \\
\addlinespace[3pt]

\multicolumn{3}{@{}l}{\textbf{Mixtral $8{\times}7$B}} \\
2 A100, TP2                     & BF16 & E \\
2 A100, TP2/EP2                 & BF16 & E \\
2 A100, TP1/EP2/DP2             & BF16 & G \\
\addlinespace[3pt]

\multicolumn{3}{@{}l}{\textbf{Qwen3-30B}} \\
2 A100, $2{\times}$TP1          & BF16 & E (P/D) \\
2 A100, TP2/EP2/SP2             & BF16 & E \\
2 A100, TP2/EP2/SP2             & BF16 & G \\
2 A100, TP1/EP2/DP2             & BF16 & G \\
2 B200, TP1/EP2/DP2             & BF16 & G \\
\addlinespace[3pt]

\multicolumn{3}{@{}l}{\textbf{Qwen3.6-35B}} \\
2 A100, TP2/EP2/SP2             & BF16 & E \\
\addlinespace[3pt]

\multicolumn{3}{@{}l}{\textbf{Qwen3-235B}} \\
8 B200, TP8                     & BF16 & G \\
8 B200, TP8/EP8/SP8              & BF16 & G \\
8 B200, $2{\times}$(TP4/EP4/SP4) & BF16 & G (P/D) \\
4 B200, TP4/EP4/SP4              & FP8  & E \\
\bottomrule
\end{tabularx}

\smallskip
\begin{minipage}{\columnwidth}
\small
\textit{Notes:} E = eager execution; G = CUDA graphs.
GPU counts are totals across the deployment.
For P/D, $2{\times}$ denotes separate prefill and decode groups.
\end{minipage}
\end{table}

\subsection{vLLM Configuration}
Table~\ref{tab:trace_vllm} shows the vLLM settings used throughout the entirety of workload captures. Due to disaggregated memory constraints, maximum batched tokens changed from 2,048 to 256 for DeepSeek-V3 and Maverick P/D to avoid out-of-memory errors.

\begin{table}[tbp]
\centering
\caption{vLLM settings for the traced workloads. Scheduler limits and the
GPU memory target vary by configuration.}
\label{tab:trace_vllm}
\small
\setlength{\tabcolsep}{3pt}
\renewcommand{\arraystretch}{1.08}
\begin{tabularx}{\columnwidth}{@{}
  >{\raggedright\arraybackslash}p{0.40\columnwidth}
  >{\raggedright\arraybackslash}X@{}}
\toprule
\textbf{Setting} & \textbf{Value} \\
\midrule
Inference engine & Modified vLLM V1, \texttt{0.19.2.dev0} \\
PyTorch & \texttt{2.11.0} \\
CUDA compiler & \texttt{nvcc} 13.0.88 \\
Maximum model length & 8,192 tokens \\
Engine dtype & BF16 \\
Weight precision & BF16, FP8, or INT4 by checkpoint \\
Chunked prefill & Enabled \\
Prefix caching & Disabled \\
vLLM custom all-reduce & Disabled \\
EP communication & AllGather / ReduceScatter over NCCL \\
P/D KV transfer & NIXL \\
Execution mode & Eager or \texttt{PIECEWISE} CUDA graphs \\
Maximum batched tokens & Usually 2,048; see note below \\
Maximum sequences & 8, 64, or 256 \\
GPU memory target & 85--97\% \\
Profiler & NVIDIA Nsight Systems 2026.5.1 \\
\bottomrule
\end{tabularx}
\smallskip
\begin{minipage}{\columnwidth}
\small
\textit{Note:} DeepSeek-V3 and Maverick P/D use a maximum
of 256 batched tokens; most runs use 2,048.
\end{minipage}
\end{table}

\section{All Workloads Evaluated}\label{sec:app_workloads}
Table~\ref{tab:full_traces} shows the full workloads we captured across our single node deployments. P/D denotes separate prefill and decode groups. Precision is in reference to the model's weights. All other runs use aggregated serving.

\begin{table}[tbp]
\centering
\caption{Total and active parameters per token for the evaluated models, in billions.}
\label{tab:model_sizes}
\small
\setlength{\tabcolsep}{4pt}
\begin{tabularx}{\columnwidth}{@{}Xrr@{}}
\toprule
\textbf{Model} & \textbf{Total Parameters} & \textbf{Active Parameters} \\
\midrule
DeepSeek-V3~\cite{10.1145/3695053.3731412}          & 671   & 37   \\
Kimi-K2-Instruct~\cite{kimiteam2026kimik2openagentic}     & 1,000 & 32   \\
Kimi-K2-Thinking~\cite{kimiteam2026kimik2openagentic}     & 1,000 & 32   \\
Llama 4 Maverick~\cite{Meta2025Llama4}     & 400   & 17   \\
Mixtral $8{\times}7$B~\cite{jiang2024mixtralexperts} & 46.7 & 12.9 \\
Qwen3-30B~\cite{yang2025qwen3technicalreport}            & 30.5  & 3.3  \\
Qwen3.6-35B~\cite{yang2025qwen3technicalreport}          & 35    & 3    \\
Qwen3-235B~\cite{yang2025qwen3technicalreport}           & 235   & 22   \\
\bottomrule
\end{tabularx}
\end{table}

\section{A100 and B200 Comparisons}
\label{sec:a100_b200}
To further analyze how different hardware behaves under the same workload, we run the same Qwen3-30B workload on $2\times$A100 and $2\times$B200 configurations. Each configuration uses TP1/EP2/DP2.

\subsection{Collective Input Size Per Rank}
\begin{figure}[tbp]
    \centering
    \includegraphics[width=\columnwidth]{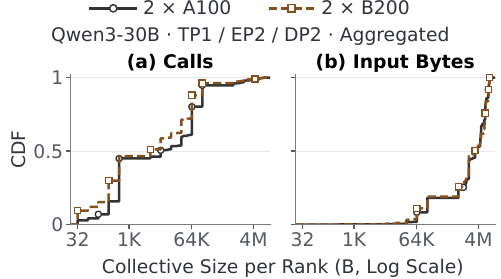}
    \caption{Collective input size distributions by call count and input bytes on A100 and B200 GPUs.}
    \Description{Two CDF plots show that the B200 capture contains more small collective inputs, while large inputs account for most bytes in both captures.}
    \label{fig:a100_b200_message_size}
\end{figure}

Figure~\ref{fig:a100_b200_message_size} shows that collective inputs are generally smaller in the B200 capture. The median input size decreases from 8.19 KB on A100 to 4.10 KB on B200, while the 95th percentile decreases from 1.05 MB to 131.07 KB. However, the byte-weighted distributions remain similar, with medians of 3.22 MB and 3.16 MB, respectively. Thus, smaller operations are more frequent on B200, but large inputs still account for most collective bytes in both captures.

\subsection{Collective Communication Totals}
\begin{figure}[tbp]
    \centering
    \includegraphics[width=\columnwidth]{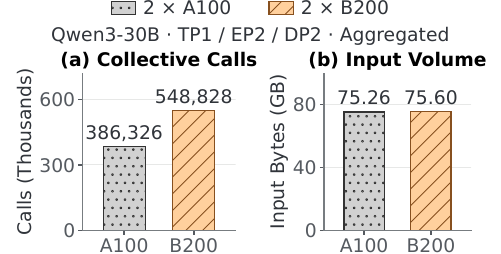}
    \caption{Total collective calls and input bytes for the matched A100 and B200 workloads.}
    \Description{A100 records 386,326 participant calls and 75.26 GB of collective inputs, compared with 548,828 calls and 75.60 GB on B200.}
    \label{fig:a100_b200_collective_totals}
\end{figure}

The B200 experiment demonstrated 548,828 collective participant calls, while the A100 totaled 386,326 (Figure~\ref{fig:a100_b200_collective_totals}), corresponding to an increase of 42.1\%, whereas total collective input volume only changes by 0.46\%, from 75.26 GB to 75.60 GB. These results show that although the total communication volumes are similar, they differ in their operation counts.

\subsection{Collective Protocol Selection}
Our analysis shows AllGather (1.05 MB per rank) and ReduceScatter (2.10 MB per rank) operations use RING with SIMPLE on the A100s and RING with LL on the B200s. This difference is consistent with NCCL's architecture optimized tuning, which selects the communication protocol based on estimated latency and bandwidth costs.

\section{Expert Activation Communication}
\label{sec:activation_comm}

For the disaggregated DeepSeek-V3 and Qwen3-235B traces, we look at the raw routing and communication records for each of the four-GPU groups. For each token at each layer, we recorded the GPUs holding its selected experts. Since our vLLM communication backend is set to AllGather-ReduceScatter, the communication implementation uses AllGather to distribute activation rows to every GPU in the group, including GPUs with no selected expert for some rows.

The models reach this step differently. DeepSeek uses ReduceScatter before normalization and routing, leaving each GPU with a different partition of completed activation rows. These rows are subsequently gathered for expert computation. Qwen3-235B instead produces replicated activations through AllReduce, normalizes them, and then locally partitions the token rows before routing. Its dispatch AllGather therefore needs to reconstruct an activation tensor that existed before partitioning. This suggests different opportunities: selective redistribution for DeepSeek-V3, and potentially retaining and reusing the earlier replicated activations for Qwen3-235B.

\begin{table}[tbp]
\centering
\small
\setlength{\tabcolsep}{2pt}
\begin{tabularx}{\columnwidth}{@{}Xrrrrr@{}}
\toprule
& \multicolumn{2}{c}{\textbf{Reduction (\%)}}
& \multicolumn{3}{c}{\textbf{Remote Delivery Volume (GB)}} \\
\cmidrule(lr){2-3}\cmidrule(l){4-6}
\textbf{Model}
& \textbf{Prefill}
& \textbf{Decode}
& \textbf{Current}
& \textbf{Projected}
& \textbf{Reduction} \\
\midrule
DeepSeek-V3 & 21.842 & 21.737 & 113.34 & 88.60  & 24.74 \\
Qwen3-235B  & 9.155  & 9.065  & 209.94 & 190.75 & 19.19 \\
\bottomrule
\end{tabularx}
\caption{Projected savings from delivering activation rows only to selected expert owners, showing percentage reductions per worker group and remote delivery volumes summed across both groups, excluding padding.}
\label{tab:expert_activation_comm}
\end{table}

For each non-padding token at each layer, we check which of the other three GPUs holds its destination experts. We then compare these destinations with AllGather, which distributes the activation row to every GPU in the group. For example, a DeepSeek row from GPU~0 may select experts only on GPUs~0 and~3, yet AllGather also delivers it to GPUs~1 and~2. Table~\ref{tab:expert_activation_comm} shows the percentages of remote tokens to GPUs without the selected routed experts. Approximately 22\% of remote tokens in DeepSeek-V3 and 9\% in Qwen3-235B have no selected expert at their destination. If the implementation could route directly to their selected expert owners, DeepSeek-V3 and Qwen3-235B could potentially reduce their total traffic volume by 24.74~GB and 19.19~GB, respectively. These results show that some of the communication comes from the choice of AllGather rather than the actual placement of experts, but suggests a co-design between collective communication and expert routing may lead to optimizations.

\end{document}

%% file: serving_diagram.tex
\begin{tikzpicture}[
  x=1.175bp, y=1.175bp,
  font=\sffamily,
  every node/.style={inner sep=0pt, outer sep=0pt, anchor=center},
  sec_lbl/.style={text=cText, font=\sffamily\bfseries\fontsize{9bp}{10.8bp}\selectfont, text height=6.5bp, text depth=1.8bp},
  box_lbl/.style={text=cText, font=\sffamily\fontsize{9bp}{10.8bp}\selectfont, text height=6.5bp, text depth=0.6bp},
  gpu_lbl/.style={text=cText, font=\sffamily\fontsize{9bp}{10.8bp}\selectfont, text height=6.5bp, text depth=0pt},
  arr_lbl/.style={text=cArrText, font=\sffamily\fontsize{9bp}{10.8bp}\selectfont, align=center}
]
  \useasboundingbox (0, 0) rectangle (203.8500, 136.0440);
  \fill[white] (0, 0) rectangle (203.8500, 136.0440);

  \definecolor{cText}{HTML}{1A1A1A}
  \definecolor{cOuterFill}{HTML}{F2F2F2}
  \definecolor{cOuterDraw}{HTML}{5A5A5A}
  \definecolor{cUniGpuFill}{HTML}{E5E2EB}
  \definecolor{cUniGpuDraw}{HTML}{5A5A5A}
  \definecolor{cPreGpuFill}{HTML}{DCE5EF}
  \definecolor{cPreGpuDraw}{HTML}{5A5A5A}
  \definecolor{cDecGpuFill}{HTML}{F2E4D9}
  \definecolor{cDecGpuDraw}{HTML}{5A5A5A}
  \definecolor{cArrFill}{HTML}{EAE2E4}
  \definecolor{cArrDraw}{HTML}{5A5A5A}
  \definecolor{cArrText}{HTML}{1A1A1A}

  \path (20.7081, 119.7524) rectangle node[sec_lbl] {(a) Aggregated Serving} (183.1419, 136.0440);

  \filldraw[fill=cOuterFill, draw=cOuterDraw, line width=0.95bp, line join=miter]
    (20.7081, 70.8959) rectangle (183.1419, 119.7524);

  \path (20.7081, 104.4249) rectangle node[box_lbl] {Unified Instance (Prefill + Decode)} (183.1419, 119.7524);

  \filldraw[fill=cUniGpuFill, draw=cUniGpuDraw, line width=0.85bp, line join=miter]
    (25.4623, 91.8755) rectangle node[gpu_lbl] {GPU 0} (60.7223, 104.4249);
  \filldraw[fill=cUniGpuFill, draw=cUniGpuDraw, line width=0.85bp, line join=miter]
    (64.6841, 91.8755) rectangle node[gpu_lbl] {GPU 1} (99.9441, 104.4249);
  \filldraw[fill=cUniGpuFill, draw=cUniGpuDraw, line width=0.85bp, line join=miter]
    (103.9059, 91.8755) rectangle node[gpu_lbl] {GPU 2} (139.1659, 104.4249);
  \filldraw[fill=cUniGpuFill, draw=cUniGpuDraw, line width=0.85bp, line join=miter]
    (143.1277, 91.8755) rectangle node[gpu_lbl] {GPU 3} (178.3877, 104.4249);
  \filldraw[fill=cUniGpuFill, draw=cUniGpuDraw, line width=0.85bp, line join=miter]
    (25.4623, 75.8774) rectangle node[gpu_lbl] {GPU 4} (60.7223, 88.4268);
  \filldraw[fill=cUniGpuFill, draw=cUniGpuDraw, line width=0.85bp, line join=miter]
    (64.6841, 75.8774) rectangle node[gpu_lbl] {GPU 5} (99.9441, 88.4268);
  \filldraw[fill=cUniGpuFill, draw=cUniGpuDraw, line width=0.85bp, line join=miter]
    (103.9059, 75.8774) rectangle node[gpu_lbl] {GPU 6} (139.1659, 88.4268);
  \filldraw[fill=cUniGpuFill, draw=cUniGpuDraw, line width=0.85bp, line join=miter]
    (143.1277, 75.8774) rectangle node[gpu_lbl] {GPU 7} (178.3877, 88.4268);

  \path (6.8418, 54.6104) rectangle node[sec_lbl] {(b) Disaggregated Serving} (197.0082, 70.8959);

  \filldraw[fill=cOuterFill, draw=cOuterDraw, line width=0.95bp, line join=miter]
    (6.8418, 5.7539) rectangle (83.1065, 54.6104);
  \path (6.8418, 39.2829) rectangle node[box_lbl] {Prefill Instance} (83.1065, 54.6104);

  \filldraw[fill=cPreGpuFill, draw=cPreGpuDraw, line width=0.85bp, line join=miter]
    (11.5960, 26.7335) rectangle node[gpu_lbl] {GPU 0} (42.9932, 39.2829);
  \filldraw[fill=cPreGpuFill, draw=cPreGpuDraw, line width=0.85bp, line join=miter]
    (46.9550, 26.7335) rectangle node[gpu_lbl] {GPU 1} (78.3523, 39.2829);
  \filldraw[fill=cPreGpuFill, draw=cPreGpuDraw, line width=0.85bp, line join=miter]
    (11.5960, 10.7354) rectangle node[gpu_lbl] {GPU 2} (42.9932, 23.2848);
  \filldraw[fill=cPreGpuFill, draw=cPreGpuDraw, line width=0.85bp, line join=miter]
    (46.9550, 10.7354) rectangle node[gpu_lbl] {GPU 3} (78.3523, 23.2848);

  \filldraw[fill=cOuterFill, draw=cOuterDraw, line width=0.95bp, line join=miter]
    (120.7436, 5.7539) rectangle (197.0082, 54.6104);
  \path (120.7436, 39.2829) rectangle node[box_lbl] {Decode Instance} (197.0082, 54.6104);

  \filldraw[fill=cDecGpuFill, draw=cDecGpuDraw, line width=0.85bp, line join=miter]
    (125.4977, 26.7335) rectangle node[gpu_lbl] {GPU 4} (156.8950, 39.2829);
  \filldraw[fill=cDecGpuFill, draw=cDecGpuDraw, line width=0.85bp, line join=miter]
    (160.8568, 26.7335) rectangle node[gpu_lbl] {GPU 5} (192.2540, 39.2829);
  \filldraw[fill=cDecGpuFill, draw=cDecGpuDraw, line width=0.85bp, line join=miter]
    (125.4977, 10.7354) rectangle node[gpu_lbl] {GPU 6} (156.8950, 23.2848);
  \filldraw[fill=cDecGpuFill, draw=cDecGpuDraw, line width=0.85bp, line join=miter]
    (160.8568, 10.7354) rectangle node[gpu_lbl] {GPU 7} (192.2540, 23.2848);

  \filldraw[fill=cArrFill, draw=cArrDraw, line width=0.90bp, line join=miter]
    (86.4740, 22.9974) -- (111.4333, 22.9974) -- (111.4333, 20.3151)
    -- (117.3760, 25.8713) -- (111.4333, 31.4275) -- (111.4333, 28.7452)
    -- (86.4740, 28.7452) -- cycle;
  \path (83.1065, 33.2000) rectangle node[arr_lbl] {KV Cache\\Transfer} (120.7436, 50.2548);
\end{tikzpicture}%